\documentclass[article]{achemso}

\makeatletter
\expandafter\let\csname ver@natbib.sty\endcsname\relax
\expandafter\let\csname ver@mciteplus.sty\endcsname\relax

\makeatother
\usepackage[style=chem-acs, backend = biber, articletitle=true]{biblatex}
\usepackage{lipsum,capt-of,graphicx}
\usepackage{hyperref}
\usepackage{comment}
\usepackage[version=4,arrows=pgf-filled,textfontname=sffamily,mathfontname=mathsf]{mhchem}
\bibliography{iSCAT_Degrade_references}

\author{Enrique Arévalo Rodríguez}
\affiliation{Condensed Matter Physics Center, IFIMAC, Madrid, Spain}
\alsoaffiliation{Department of Condensed Matter Physics, Autonomous University of Madrid, Madrid, Spain}

\author{Zara Gouw}
\affiliation{Hague University of Applied Science}

\author{Ferry Prins}
\email{ferry.prins@uam.es}  
\affiliation{Condensed Matter Physics Center, IFIMAC, Madrid, Spain}
\alsoaffiliation{Department of Condensed Matter Physics, Autonomous University of Madrid, Madrid, Spain}

\abbreviations{iSCAT, PL}
\keywords{}

\title{Superresolution Interferometric Tracking Distinguishes Environment-Driven and Intrinsic Photodegradation in 2D Perovskites}

\begin{document}

\begin{abstract}
Light-induced degradation is a major barrier to the commercialization of metal halide perovskites, yet its kinetics are hard to isolate because the standard readout, photoluminescence (PL) imaging, requires above-bandgap excitation that itself drives degradation. Here we use interferometric scattering (iSCAT) microscopy, which relies on a below-bandgap probe, together with simultaneous PL to track degradation fronts in $\mathrm{(PEA)_2PbI_4}$ flakes with superresolution precision. Under uniform 385 nm illumination, degradation advances from the flake edges at $80$--$100$~nm/s and slows to below $50$~nm/s as the front progresses, a behavior captured by a Deal–Grove model of oxidation limited by transport through the degraded layer. Away from the edges, a focused 405 nm laser induces a different behavior: a fast, power-dependent initial stage near the laser spot, followed by a slow ($\sim$1--3~nm/s), linear and anisotropic expansion of the degraded region, which we attribute to defect-assisted degradation. Edges of PMMA-encapsulated flakes also show linear propagation at $1$--$10$~nm/s, matching the slow interior stage and an over an order of magnitude below air-exposed edges. These results show that exposure to the atmosphere sets the degradation dynamics at flake edges, and they establish iSCAT as a spatially resolved probe of degradation kinetics that complements PL.

\end{abstract}

\section{Introduction}

Metal halide perovskites possess a combination of exceptional optoelectronic properties, including high absorption coefficients~\cite{saouma_multiphoton_2017}\cite{green_emergence_2014}, tunable bandgaps~\cite{eperon_formamidinium_2014}, and long charge carrier diffusion lengths~\cite{ziegler_fast_2020}\cite{seitz_exciton_2020}. These characteristics have established them as a leading platform for advancing next-generation light-harvesting technologies, from high-efficiency solar cells~\cite{noauthor_best_nodate}\cite{liu_perovskite_2023}\cite{jia_efficient_2025} to bright light-emitting diodes~\cite{kim_comprehensive_2021}\cite{hassan_ligand-engineered_2021}. Furthermore, as solution processable~\cite{wang_solution-processable_2019} materials they hold immense promise as scalable and affordable photonic devices. Metal halide perovskites, however, possess critical stability issues compared to more traditional platforms. Chief among these is degradation under illumination, which remains a major challenge and a persistent barrier to the commercial viability of perovskite-based devices~\cite{silverman_durability_2025}\cite{zhang_degradation_2022}.

To date, photoluminescence (PL) imaging has served as the primary probe of light-induced degradation in metal halide perovskites~\cite{de_quilettes_impact_2015}\cite{soufiani_lessons_2017}\cite{ji_self-supervised_2023} owing to its sensitivity to the electronic changes that accompany structural decomposition. This approach, however, has two intertwined limitations. First, PL is inherently invasive: generating a PL signal requires above-bandgap illumination at fluences that can themselves seed or accelerate the degradation pathways under investigation~\cite{ruan_light_2019}\cite{fang_unravelling_2018}. Second, perovskites are well known to undergo photobrightening under illumination~\cite{dequilettes_photo-induced_2016}\cite{chen_light_2017}, a transient, degradation-independent rise in PL intensity that can obscure the true optical signatures of degradation. As a result, PL intensity changes cannot be unambiguously attributed to degradation alone, motivating the need for more non-invasive probes to understand light-induced degradation dynamics.

To circumvent these difficulties, other techniques have been employed, including absorption spectroscopy~\cite{leijtens_overcoming_2013}\cite{bryant_light_2016} and X-ray diffraction-based methods~\cite{lilly_is_2026}\cite{yang_investigation_2015}\cite{chen_situ_2017}. However, these approaches either lack the spatial resolution required to visualize local changes in the material or are incompatible with in-situ operation. In this context, interferometric scattering microscopy (iSCAT)~\cite{ortega_arroyo_interferometric_2016}\cite{dahmardeh_self-supervised_2023} offers a promising alternative. Because iSCAT relies on elastic scattering of below-bandgap light rather than above-bandgap absorption~\cite{ginsberg_interferometric_2025}\cite{taylor_interferometric_2019}. it probes the sample without photoexciting it, avoiding the illumination-driven artifacts of PL-based measurements. At the same time, its high sensitivity to local changes in refractive index~\cite{gruber_early_2024} makes it well suited to track the phase transformations that occur during degradation, with a sensitivity that potentially exceeds that of PL imaging. Over the past few years, iSCAT has been successfully employed to track charge‑discharge dynamics~\cite{utterback_operando_2023}\cite{merryweather_operando_2021}, demonstrating that its high sensitivity enables direct visualization of ion transport at the microscale. Moreover, more recent work on perovskite nanocrystals \cite{gruber_high-throughput_2026} has showcased its capability to determine the size of quantum dots with high spatial and temporal resolution, while also demonstrating that iSCAT can track the size evolution of these nanocrystals as they undergo light-induced transformation. 

\begin{figure}[t]
    \centering
    \includegraphics[width = \linewidth]{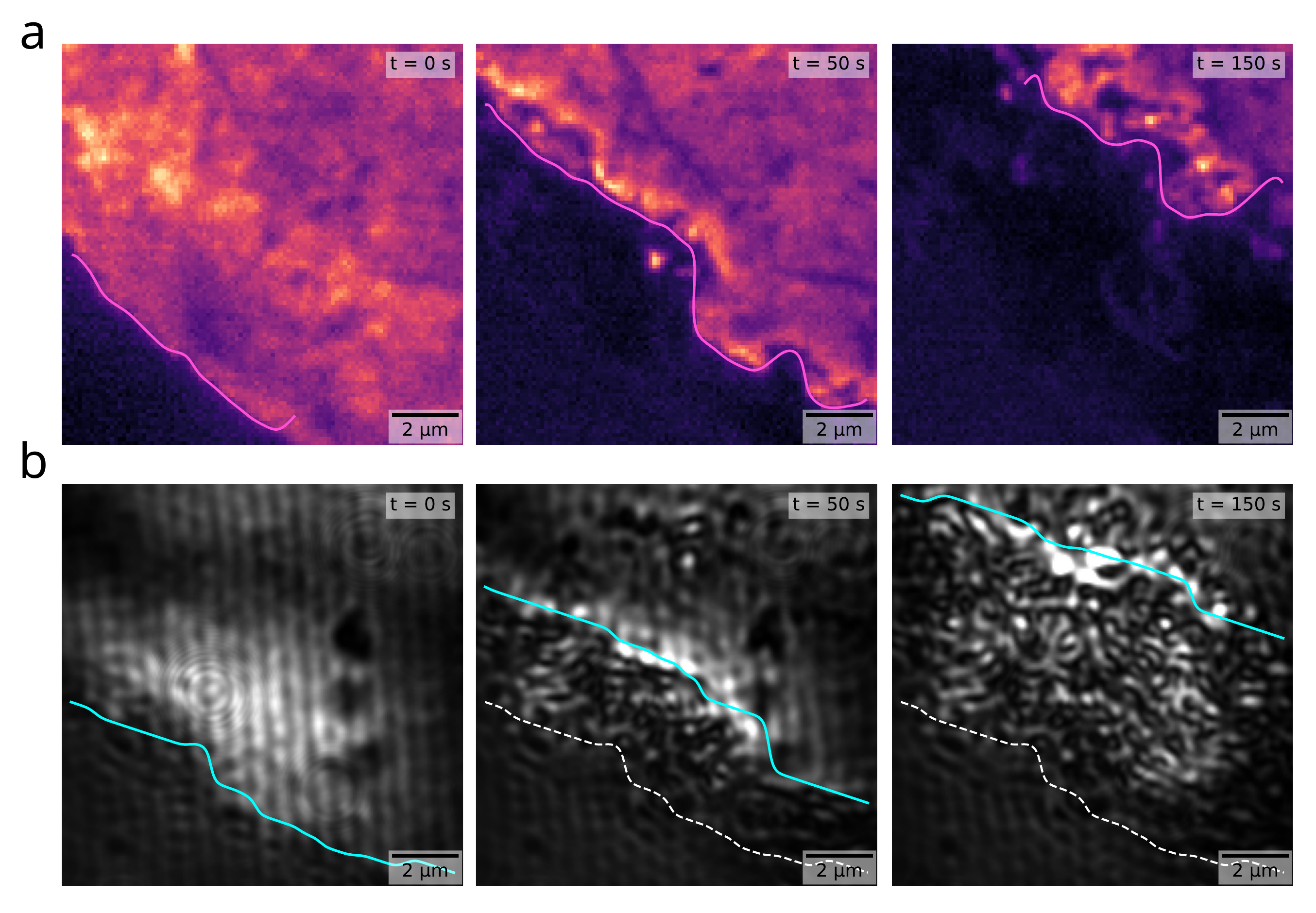}
    \caption{ Simultaneous visualization of perovksite degradation with iSCAT and PL microscopies. a. PL images at 0, 50 and 150 s upon illumination, with solid lines used to indicate the detected edge. b. iSCAT images at the same time frames, solid line indicates the material edge, dashed line is the edge at the first illuminated frame.  }
    \label{fig1}
\end{figure}

\section{Results and discussion}

Here, we use iSCAT to track light-induced degradation in $\mathrm{(PEA)_2PbI_4}$ flakes non-invasively and with superresolution spatial resolution. Under uniform LED illumination, the degradation front advances from the flake edge and decelerates from $80$--$100\,\mathrm{nm\,s^{-1}}$ to below $50\,\mathrm{nm\,s^{-1}}$. This deceleration is well captured by a Deal-Grove fit, originally developed for the thermal oxidation of silicon, suggesting a transition from reaction-limited to diffusion-limited growth as degradation proceeds. To probe degradation away from the edge, we use a focused laser to induce it locally inside the crystal. In this configuration, degradation spreads slowly and anisotropically and follows two stages: a fast initial phase near the laser spot, followed by a slow, linear phase as the front moves outward. The front also shows strong spatial heterogeneity, consistent with defect-assisted degradation. Finally, to test whether the edge dynamics remain in the interior of the material, we encapsulate the flakes with PMMA and repeat the edge measurements. The dynamics change from Deal-Grove to purely linear, closely matching those observed away from the edge. This suggests that the Deal-Grove kinetics at bare edges arise from the diffusion of environmental species, such as oxygen and moisture, into the crystal while the slower linear propagation reflects defect-assisted degradation that proceeds without a supply of environmental species. These results establish iSCAT as a versatile tool for spatially resolved, non-invasive studies of perovskite degradation, capable of disentangling environment-independent and environment-driven pathways.

To directly resolve the spatiotemporal dynamics of perovskite degradation, we use a multi-mode microscope with simultaneous PL and iSCAT detection paths. The microscope uses a pulsed diode laser as the iSCAT probe (760 nm) and a blue LED (385 nm) for the photoexcitation, simultaneously inducing photodegradation and providing above-bandgap illumination for PL imaging. A combination of long-pass and band-pass filters is used to block unwanted light from reaching the respective CMOS cameras. Flakes of 2D perovskite $\mathrm{(PEA)_2PbI_4}$ are used because their efficient PL emission and homogeneous layering make them well suited for both PL and iSCAT experiments. Raw images of the iSCAT degradation process are shown in Figure~\ref{fig1}b, in which the degradation front is tracked as the edge of the homogeneous material region, marked by the solid cyan line. For PL, we process the image to show the same field-of-view as the iSCAT and plot it in Figure~\ref{fig1}a. The degradation appears as a lack of emission for the PL channel, while the iSCAT probe sees it as a reduction in intensity marked by a clear transition from unaffected material to a rougher texture with many scattering center. Custom edge-detection algorithms were applied independently to the iSCAT and PL images to improve tracking and matching of the degraded region in each modality. Both iSCAT and PL images confirm that perovskite degradation is localized at the edges of the material, where it is exposed to oxygen and moisture, in agreement with previous studies~\cite{seitz_long-term_2019}.

\begin{figure}[t]
    \includegraphics[width=0.95\linewidth]{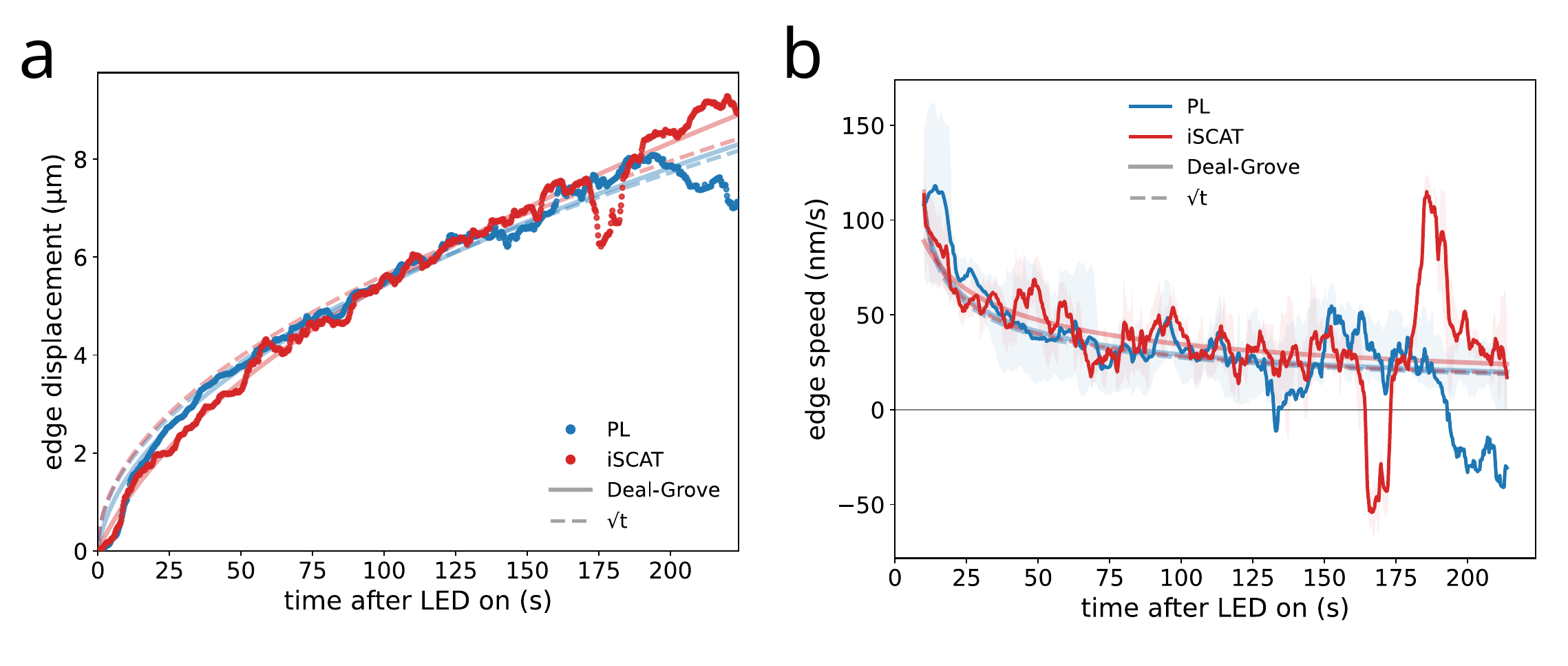}
    \caption{Propagation of the degradation front in 2D perovskites. a. Edge displacement as a function of LED exposure time, iSCAT and PL show good agreement in the edge position, both a square root fit and a Deal-Grove fit are used to fit the data, the Deal-Grove matching the iSCAT data more closely. b. Edge velocity against time, the velocity is obtained directly from the numerical derivative of the edge displacement in a.}
    \label{fig2}
\end{figure}

 Figure~\ref{fig2}a shows the average edge displacement versus time in both in the PL and iSCAT images. Critically, for both PL and iSCAT, the front does not advance at constant velocity ($r \propto t$; Figure~\ref{fig2}b) but rather shows a monotonically decreasing average speed from $80$--$100\,\mathrm{nm\,s^{-1}}$ immediately after the LED is turned on to below $50\,\mathrm{nm\,s^{-1}}$ at the end of the measurement. A decelerating front is indicative of a transport-limited process. While the simplest case would be diffusion-limited growth $\mathrm{r\propto t^{\frac{1}{2}} }$, this model does not reproduce the measured slowdown and clearly overestimates the initial speed of the iSCAT front (Figure~\ref{fig2}a,b, dashed lines). Instead, we use a Deal–Grove (DG) model, originally developed for the thermal oxidation of silicon~\cite{deal_general_1965}, which fits both datasets and captures the early-time iSCAT data that $\sqrt{t}$ misses (Figure~\ref{fig2}a,b, solid lines). In the DG model, growth proceeds in three steps: the oxidant is transported to the surface, diffuses through the already-formed oxide, and reacts with the pristine material at the oxide/material interface. Initially, the oxide offers little resistance, so growth is reaction-limited and the front advances at a nearly constant velocity; as the oxide grows, diffusion through it becomes the bottleneck and growth slows to $r \propto t^{1/2}$. Applied to our measurements, this suggests that the flake edge first degrades through direct contact with the environment, after which the reactive species must diffuse laterally through an increasingly wide degraded region to reach pristine $\mathrm{(PEA)_2PbI_4}$, in agreement with previous reports on degradation in MAPI-based solar cells~\cite{aristidou_fast_2017}.

 Using the DG model we are able to quantify reaction process step by step. The fitted crossover time $\tau_{DG} = \frac{A^2}{B}$ is around 30 s for iSCAT but only 2 s for PL, for which DG and $\sqrt{t}$ are therefore nearly indistinguishable. We attribute this to the lower signal-to-noise ratio of the PL channel (10× longer exposure, Methods) and to PL changes that are not tied to the structural front, such as photobrightening and quenching. We therefore base the kinetic analysis on the iSCAT data, which we find more reliable thanks to its higher SNR and acquisition speed, while the PL front position still agrees with iSCAT throughout the experiment. In the parabolic regime the two modes show rate constants of the same order ($D_{PL} = 0.17\pm.02\ \mu m^2s^{-1} $, and $D_{iscat} = 0.25 \pm 0.03\ \mu m^2s^{-1} $) which can be used to estimate a lower bound for the diffusion of the reactive species as $D=B/2$. Given the early crossover and lower SNR of the PL channel, we take the iSCAT value as the more reliable estimate. It exceeds reported ionic diffusion in $MAPbI_3$ ~\cite{eames_ionic_2015} by more than three orders of magnitude. This suggests that reactive species transport occurs through the degraded, more porous, regions rather than through the perovksite lattice.

\begin{figure}[t]
    \includegraphics[width = 0.9\linewidth]{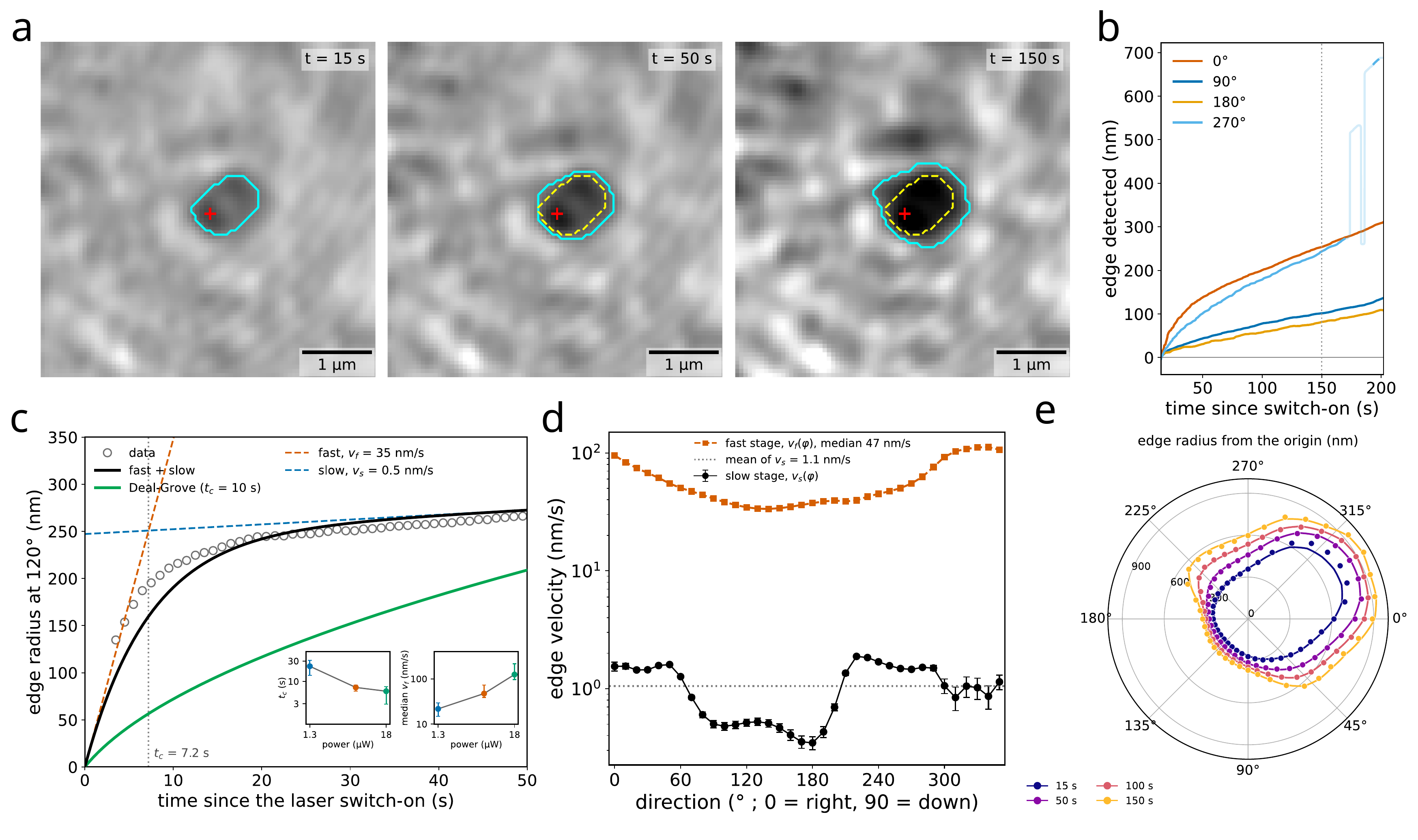}
    \caption{Superresolution tracking of perovskite degradation using iSCAT. a. Raw iSCAT images of the studied perovskite flake, edge detection is used to find the edge at different time points, in dashed lines the t=15s edge is shown as a baseline, the center is selected from the position of the origin of degradation, where the detected center of the initial centroid is found, marked with a red cross. b. edge displacement for different directions, the edge detection is optimized and smoothed via an interpolation method for each direction independently. c. Selected direction edge displacement as a function of time with best fits using a double linear fit (black) and a DG fit (green), dashed lines show the independent linear fits with the crossover time marked in a vertical dashed line. The insets show the obtained crossover time for different measurements taken at different injected laser powers (left) and the fast component median speed for the same datasets. d. Slow fit velocity as a function of direction, the fast component speed is shown in a dashed line. e. Polar plot showing the detected 2D profiles with the 2D fit using the two stage method for the 2D data and adding anisotropy.
    }
    \label{fig3}
\end{figure}

While the DG model captures the edge kinetics, it assumes that degradation is driven by species supplied from the environment. Perovskites, however, also degrade under inert atmospheres~\cite{zu_position-locking_nodate}\cite{juarez-perez_photodecomposition_2018}, suggesting that diffusion-like processes may contribute as well. To isolate these, we probe degradation in the interior of the flake, where access to the environment is restricted. We use a $405\,\mathrm{nm}$ continuous-wave diode laser as a point source at a power of $6.3\,\mu\mathrm{W}$, with a spot width of $\mathrm{FWHM} = 250\,\mathrm{nm}$ measured directly from raw, unfiltered images. Outside the laser spot, the sample is illuminated only by the iSCAT probe, so degradation is confined to the vicinity of the spot. Because the laser excites only a small region that rapidly becomes non-emissive, the PL signal is too weak for analysis and only iSCAT data were recorded for this experiment.

\begin{figure}[t]
     \centering
     \includegraphics[width=0.9\linewidth]{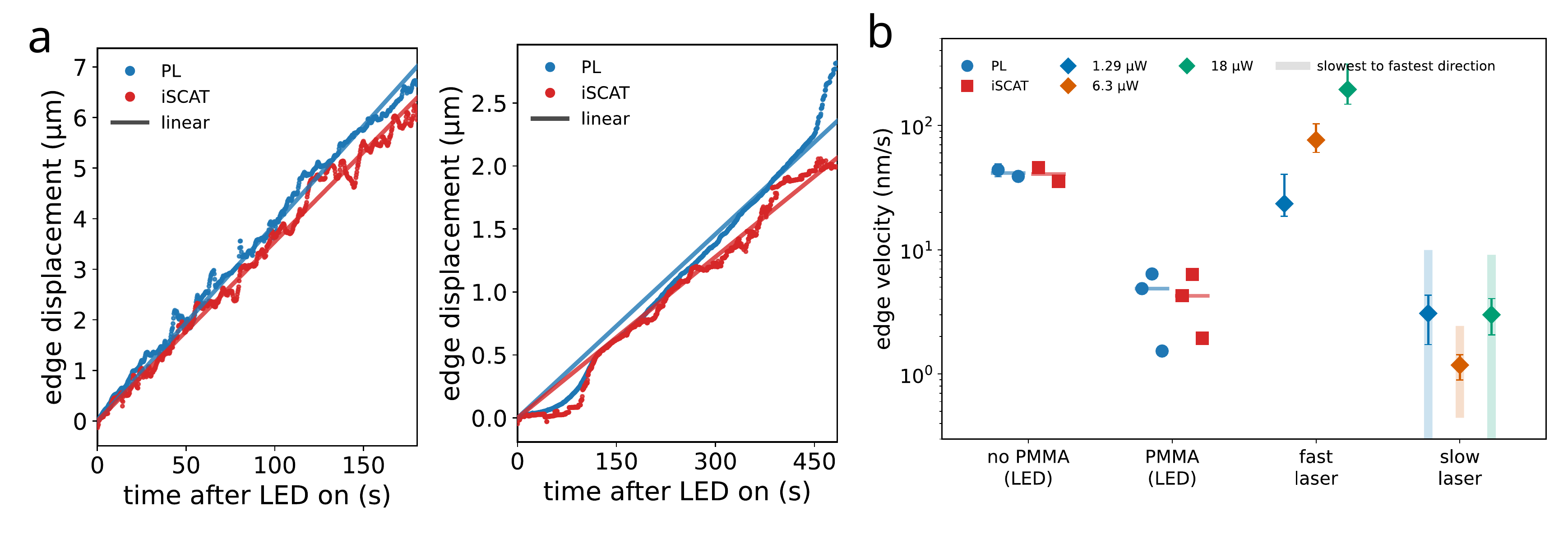}
     \caption{PMMA limits oxidation based degradation. a. Edge displacement as a function of time for two selected PMMA encapsulated crystals. b. Recovered edge velocity for each dataset studied.  }
     \label{fig4}
 \end{figure}

Figure~\ref{fig3}a shows smoothed, flat-fielded iSCAT images of a flake during degradation, with the center of degradation, defined as the centroid of the degraded region in the first frame, marked by a red cross. Degraded regions appear as dark contrast in these images, and we identify them by applying a fixed intensity threshold: a pixel is classified as degraded once its intensity falls below this value (12\%). Under localized excitation, degradation proceeds considerably more slowly than observed previously at the edge, with the front propagating less than $2\,\mu\mathrm{m}$ in about $3\,\mathrm{min}$. The front is also strongly anisotropic, extending much faster along certain directions than others. These preferred directions are not reproducible across datasets but differ from flake to flake, indicating that they originate from the local structure of each crystal. One possible explanation is a non-uniform distribution of defects that promote degradation, leading to larger front displacements along directions with a higher defect density. Nanoscale defect clusters and phase impurities have been shown to act as nucleation sites for degradation in 3D halide perovskites~\cite{macpherson_local_2022}, and similar growth-related defects may play a role in exfoliated 2D flakes. Figure~\ref{fig3}b shows the front position along each direction, measured from the center of degradation, using sub-pixel interpolation to improve visualization and fit quality.

To compare with the edge measurements under LED illumination, we fit the front positions with the same DG model. Crucially though, the DG model fails to capture the fast initial propagation. Instead, the data are much better described by a phenomenological two-step model, in which a fast linear propagation near the laser spot crosses over smoothly to a slow linear propagation:
\begin{equation}
    \frac{dr}{dt} = v_f(\varphi)\,e^{-t/t_c} + v_s(\varphi)\left(1 - e^{-t/t_c}\right),
    \label{eq:twostep}
\end{equation}
where $\varphi$ is the propagation direction, $v_f$ and $v_s$ are the fast and slow velocities, and $t_c$ is the crossover time. For each angle, we perform the fit to the detected position following:
\begin{equation}
    r(t)= r_0 + v_f(\varphi)\,t_c(1-e^{-t/t_c}) + v_s(\varphi)\,(t-t_c(1-e^{-t/tc}))
    \label{eq:integrated}
\end{equation}

Figure~\ref{fig3}c compares both fits with the data for a selected direction. The two-step model describes the data better than the DG model for all directions and datasets measured. Specifically, the double-linear model fits the data with an rms deviation of 22~nm, against 126~nm for DG, thus $\mathrm{\Delta\,BIC = +955}$ in favour of the double-linear model. This indicates that, away from the atmosphere-exposed edge, degradation is not limited by diffusion through the degraded region; instead, the linear slow phase points to a front advancing at a constant rate set by local processes.

While phenomenological, the two-step model points to two distinct driving mechanisms. The fast component increases with laser power, and the crossover occurs at a radius where the accumulated dose reaches approximately $1\,\mu\mathrm{J}\,\mu\mathrm{m}^{-2}$ in all datasets, indicating that it is driven directly by excitation within the laser spot.

After the crossover, the front advances at an almost constant velocity rather than slowing down as the DG model predicts, consistent with reaction-limited degradation. For the dataset at $6.3\,\mu\mathrm{W}$, the slow velocity varies by nearly a factor of 5 between directions ($0.39$--$1.9\,\mathrm{nm\,s^{-1}}$), whereas the fast velocity varies by less than a factor of 2 ($47.2$--$74.7\,\mathrm{nm\,s^{-1}}$), as expected for a component driven directly by the laser. 

The slow stage, which proceeds outside the directly illuminated region, does not depend on the power: the mean $v_s$ stays at $1$--$2.6~nm~s^{-1}$ between $1.3$ and $18 \mu W$, indicating that the front propagates without being driven by it. Furthermore, the strong directional variation of the slow component is consistent with local inhomogeneities in the flake, possibly defects acting as degradation promoters along certain directions.

Figure~\ref{fig3}d shows the direction-dependent velocities obtained from a 2D model fitted simultaneously to all 36 directions, and Figure~\ref{fig3}e shows the resulting fit as a polar plot, demonstrating good agreement with the data. The 2D fit applies \ref{eq:integrated} to all 36 direction simultaneously, it leaves $v_f (\varphi)$ and $v_s (\varphi)$ free for all directions and uses a single crossover time shared by all. 

To test whether the DG-like kinetics of the edge-initiated front arise from environmental species, we repeat the LED measurements on flakes isolated from the atmosphere by encapsulation. Here, we focus on the edge measurements, since the single-point-source experiments already probe the interior of the flake which is shielded from the environment by the surrounding material. The crystals are prepared in the same way and from the same perovskite solution. These are exfoliated to get smaller sized crystals, after which, a PMMA (A2) solution is drop-cast on top once the flakes have dried, after deposition the PMMA is cured for 5 minutes at 100ºC.

Figure~\ref{fig4}a shows the front position at two edges of PMMA-encapsulated flakes. In contrast to the unencapsulated samples, the DG model no longer describes the data; instead, both PL and iSCAT show a linear advance of the front, as observed for the slow component in the single-point-source experiments. The front velocities support this correspondence (Figure~\ref{fig4}b), with the slow component in the laser experiments and the edge velocity in the encapsulated samples ($\mathrm{1-10\ cm^2s^{-1}}$) overlaps with the slow component of the laser experiments ($\mathrm{0-2.6\ cm^2s^{-1}}$), suggesting that both reflect the same environment-independent, defect-assisted process.

\section{Conclusion}

In conclusion, we have used iSCAT to study the spatiotemporal dynamics of light-induced degradation in $\mathrm{(PEA)_2PbI_4}$ flakes, establishing iSCAT and PL imaging as complementary techniques. Under uniform illumination in air, both techniques show that degradation starts at the flake edges and follows Deal-Grove kinetics, consistent with a process limited by the diffusion of environmental species through the degraded region. In contrast, both encapsulated flakes and the flake interior show a linear front propagation that is over an order of magnitude slower, which we attribute to defect-assisted degradation within the material, independent of environmental species. These results show that encapsulation fundamentally changes the degradation kinetics of perovskites and establish iSCAT as a versatile, non-invasive tool for spatially resolved operando studies of degradation.

More profoundly, this paper aims to position iSCAT as a complementary tool to PL microscopy in materials science, offering the advantages of below-bandgap illumination and high-speed, super-resolution imaging. It is particularly well positioned to study phase transitions in microscale materials.

\section{Experimental section}

\subsection{Sample preparation.}

The 2D perovskites, $\mathrm{(PEA)_2PbI_4}$, samples were prepared following reported techniques~\cite{seitz_exciton_2020}. In short, the precursors $\mathrm{PEAI}$ and $\mathrm{PbI}$ were mixed in a stoichiometric ratio (2:1) and dissolved in DMF with a concentration of 0.2 M. The solution is drop-casted onto glass coverslips and heated to 70ºC to dry it. After the solvent was evaporated, micrometer sized crystals were formed, clean perovskite crystals were exfoliated from the larger cr. In the case of the PMMA samples, some of the crystals are mechanically exfoliated onto a new coverslip to get smaller flakes, the PMMA (A2) is then drop casted on top of these and heated at 100ºC for 5 minutes. All chemicals were used as purchased ($\mathrm{PbI_2}$, Sigma Aldrich, $\mathrm{PEAI}$, GreatCellSolar). Before deposition, the coverslips were cleaned with a sonication bath followed by 3 minutes exposure to ozone in a home-built ozone cleaner. All synthesis was done inside a N2 filled glovebox, Inert, including the drop casting, mechanical exfoliation and PMMA encapsulation.

\subsection{Multichannel microscope}

A custom built microscope was used for the acquisition of the iSCAT and PL images using the same setup as previous reports~\cite{arevalo_rodriguez_quantifying_2026}. A Nikon eclipse Ti2 inverted microscope was used as the main microscope body. For pump-laser experiments a dichoric mirror (Semrock) is used to combine the pump and probe (Picoquant pulsed diodes) lasers before the objective (Nikon PlanFluor 100x, 1.45NA), the probe is focused on the back focal plane of the objective using a lens. For the LED measurements, a different entry of the microscope is used. Both CMOS cameras (FLIR Blackfly 28S5) are positioned after a relay lens system, after which the total magnification is 150x. Before the cameras, a combination of filters (LP for iSCAT and BP for PL) are used to remove unwanted light during measurements. Both cameras are synchronized to acquire at the same time, however, due to the low SNR of the PL, the acquisition time of the PL is set to be 10 times that of the iSCAT one, thus the fps is 800 (iSCAT) and 80 (PL). The acquisition is done using custom python code, which is available on Github (see code availability statement), for accessibility reasons, a simple GUI has been for the acquisition, all the results in the main text are acquired using the GUI.

\subsection{Definition of dose}

For a Gaussian pump of standard deviation $\sigma = \mathrm{FWHM}/2.355$ ($\mathrm{FWHM} = 250$~nm), the local fluence accumulated after a time $t$ of constant illumination is $F(r, t) = I_0\, t\, e^{-r^2/2\sigma^2}$, with $I_0$ the peak intensity. If the film transforms where $F$ exceeds a critical value $F_c$, the transformed region grows as $R_{\mathrm{dose}}(t) = \sigma\sqrt{2\ln(t/t_0)}$, with $t_0 = F_c/I_0$ the time at which the centre reaches $F_c$ (dose model, SI). The dose at the final radius $R_f = v_f t_c$ is $I(R_f)\, t_c$, where $I(r) = P\,\tilde{F}(r)$ is the intensity from the measured pump profile $\tilde{F}(r)$, normalised to unit power within 3~$\mu$ m, and $P$ is the laser power on the sample.

\section*{Supporting Information}

\begin{itemize}
    \item Details of edge detection pipelines in LED recordings.
    \item Edge detection in laser experiments.
    \item Details on resolution for iSCAT and PL.
    \item Additional laser results, including same power other directions and more powers.
    \item Dose fits and estimated dose at the crossover between fast and slow components.
\end{itemize}

\section*{Author Contributions}

Enrique Arévalo Rodríguez: conceptualization, investigation, pipeline design, data curation, writing -- review and editing. Zara Gouw: investigation data curation, review and editing Ferry Prins: conceptualization, investigation, writing -- review and editing.

\section*{Conflicts of interest}

The authors declare no conflict of interest.

\section*{Data availability}

Codes to load and analyze the data and produce all figures contained in the manuscript are available at \url{https://github.com/EaRodriguez3/iSCAT_degradation}. The data that support the findings of this study are openly accessible through the same link.

\section*{Acknowledgments}

This work was funded by the European Union (ERC, EnVision, project number 101125962). Views and opinions expressed are however, those of the author(s) only and do not necessarily reflect those of the European Union or the European Research Council Executive Agency. Neither the European Union nor the granting authority can be held responsible for them. We acknowledge additional funding from the Spanish AEI under grant agreements PID2022-141579OB-I00, PID2025-174701NB-I00, and CNS2023-143577. In addition, we acknowledge the support from the ``(MAD2D-CM)-UAM'' project funded by Comunidad de Madrid, by the Recovery, Transformation and Resilience Plan, and by NextGenerationEU from the European Union. Finally, we acknowledge support from the ``María de Maeztu'' Program for Units of Excellence in R\&D (CEX2023-001316-M).

We thank Joseph J. Thiebes for insightful discussions and his advice on how to improve the analysis pipeline.

The authors used Claude Opus 5.5 and Claude Sonnet 5.5 (Anthropic) to assist with writing and editing parts of the image-processing and edge-tracking pipeline. All code was reviewed, validated and tested on synthetic datasets by the authors. The authors take full responsibility for the code and the conclusions derived from it, the code is openly accessible at \url{https://github.com/EaRodriguez3/iSCAT_degradation}.

\printbibliography

\section{Supplementary Information}

\setcounter{figure}{0}
\renewcommand{\figurename}{Figure}
\renewcommand{\thefigure}{S\arabic{figure}}

\subsection{Edge detection of raw images, LED}

The iSCAT and PL movies are recorded at the same time. The degradation front is located in each movie independently: the iSCAT edge is taken as the ridge of the temporal change of the image, and the PL edge as the border of the still-emissive material. The t=0 is taken from the PL images, as the first step that exceeds by 10 the background noise. 

For iSCAT, the images are normalized as $\mathrm{contrast = (I - I_f) / I_0}$ and high-pass filtered, where $\mathrm{I}$ is the intensity of the frame, $\mathrm{I_f}$ is the fringe reference, taken as the median of the background frames recorded before the LED is turned on, and  $\mathrm{I_0}$ is the mean of those frames. Because the front is where the image changes, the edge is detected on a change map: the absolute difference between images 2.5 s apart, smoothed and averaged over 5 consecutive states. In each state the edge is the continuous line that follows the ridge of the change map. Tracking starts automatically in the state where this ridge is clearest and is propagated forward and backward in time, allowing the edge to move at most 3 px between consecutive states. The detected edge is smoothed along its length with a Gaussian filter to remove pixel-scale jitter.

For PL, each frame is blurred and thresholded using Otsu's method (OpenCV). The mask is cleaned with a 3×3 morphological opening and closing, and the largest bright region is kept and filled to remove inhomogeneities. The edge is the first pixel of this region along the direction of the front. It is then median-filtered over 5 states and smoothed along its length.

The localization precision was estimated from the jitter of the detected edge position about its 5 s running mean  ( $\leq$ 126 nm for iSCAT, $\leq$  72 nm for PL per state and position). This is an upper bound, as it also includes real motion of the front faster than 5 s.

\subsection{Supporting laser results}

\subsection{Injected power dependence of the slow component in the two-step fit}

\begin{figure}
    \centering
    \includegraphics[width=0.8\linewidth]{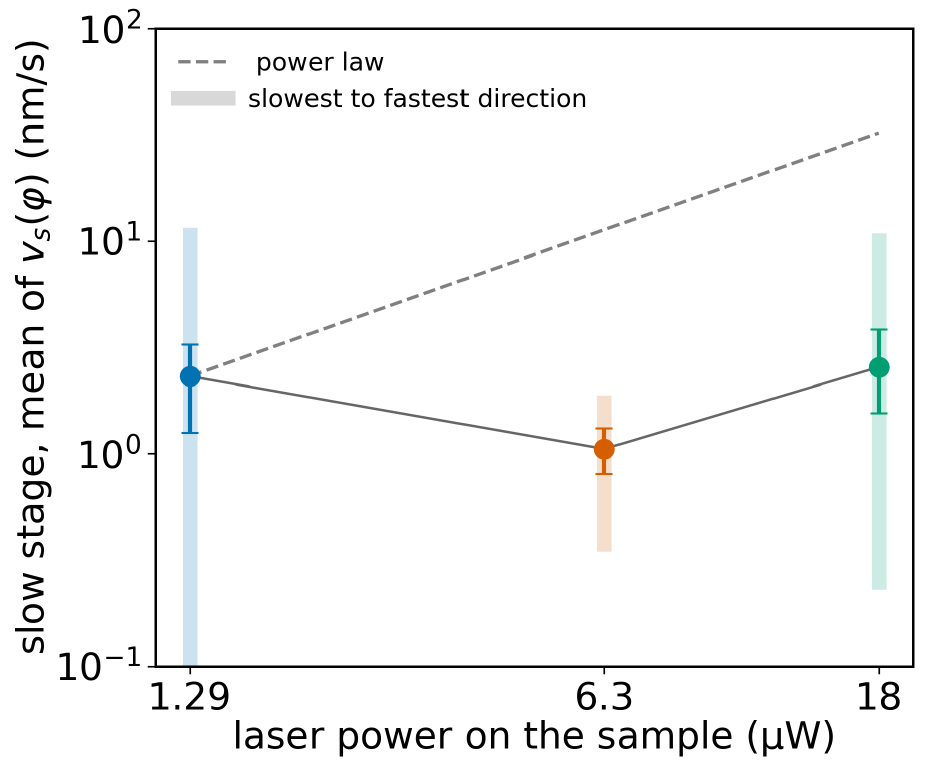}
    \caption{Average velocity of the slow component fit for the laser experiments, analog to the inset in fig~\ref{fig3}c of the main text.}
    \label{fig_si_slow_vs_pow}
\end{figure}

\subsection{Additional directions fits}

\begin{figure}
    \centering
    \includegraphics[width=0.8\linewidth]{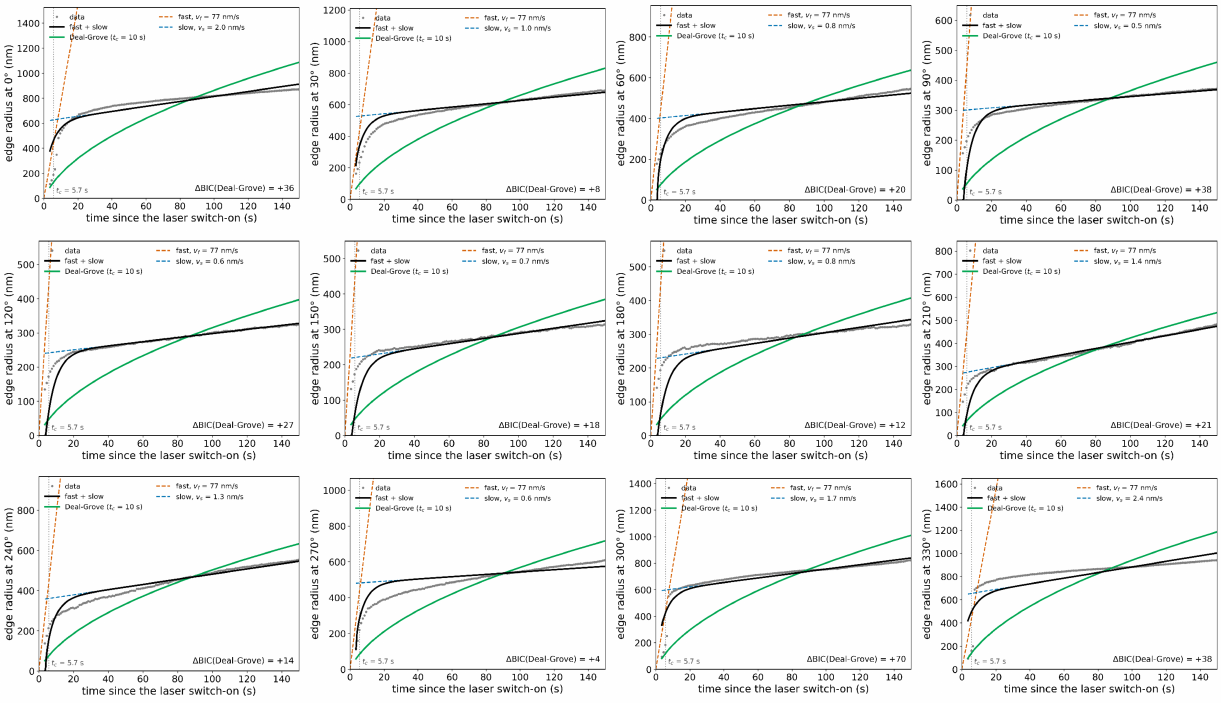}
    \caption{Fits for 16 directions from the data shown in the main text}
    \label{fig_si_all_directions_laser}
\end{figure}

We show more directions for the fits to showcase better the double linear fits. Figure~\ref{fig_si_all_directions_laser}

\begin{figure}
    \centering
    \includegraphics[width=0.8\linewidth]{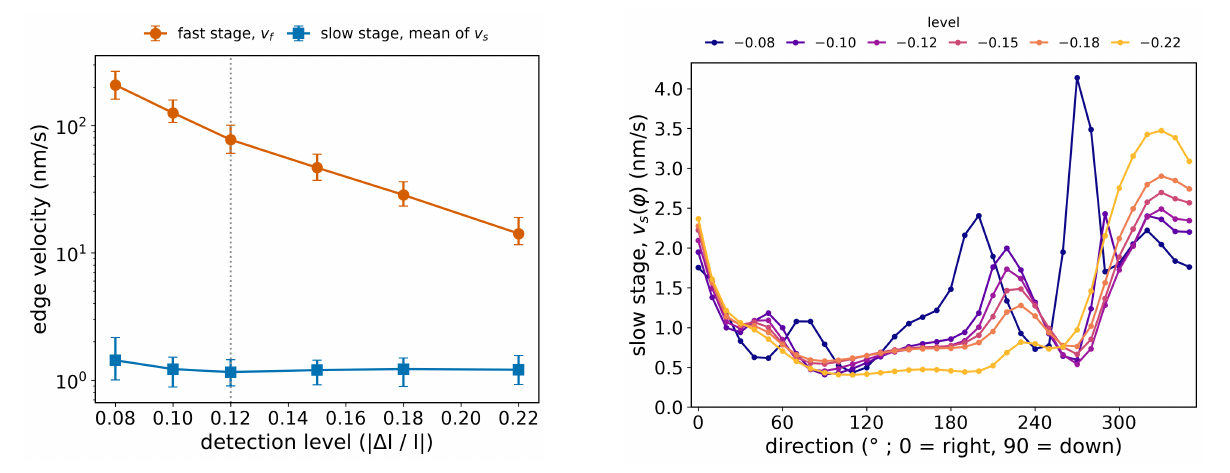}
    \caption{Threshold level dependence of the double linear fits}
    \label{fig_si_thres}
\end{figure}

The detection is also tested by altering the threshold and evaluating how the fast and slow components behave at different thresholds. For the most part, the slow component of the fit remains mostly unaffected by the threshold level except for very large variations in the threshold and only in some directions. Figure~\ref{fig_si_thres}

\subsection{Other laser measurements}

\begin{figure}
    \centering
    \includegraphics[width=0.8\linewidth]{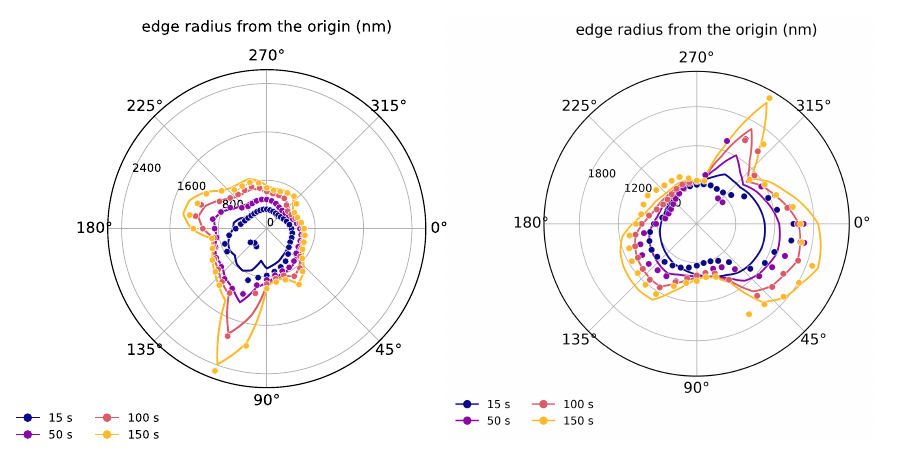}
    \caption{Other laser powers with the 2D fits}
    \label{fig_si_2D_laser}
\end{figure}

\begin{figure}
    \centering
    \includegraphics[width=0.8\linewidth]{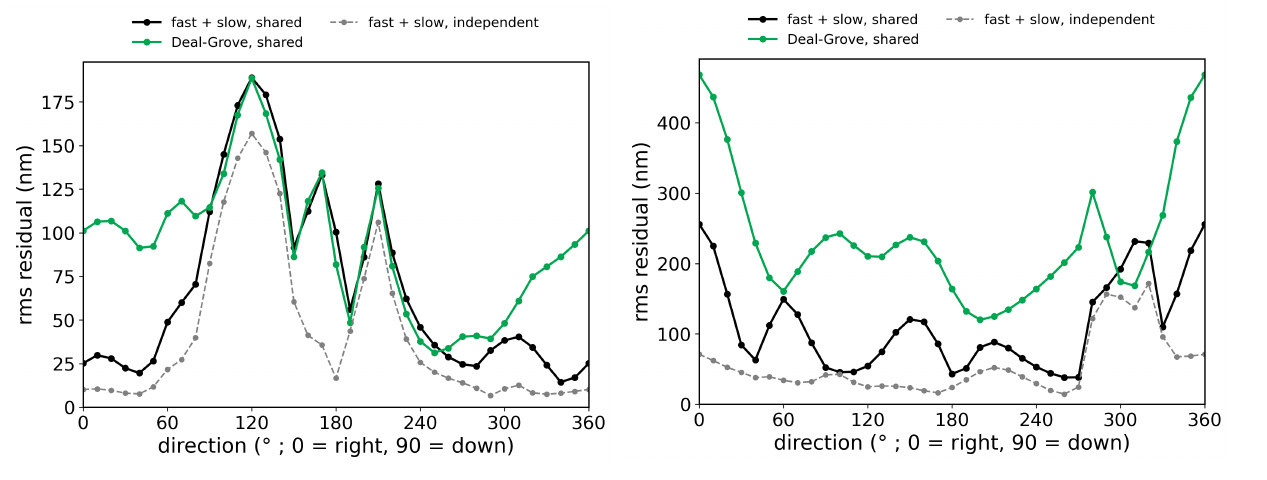}
    \caption{Residuals of the fits for other measurements besides the one of the main text}
    \label{fig_si_res_other_pow}
\end{figure}

Two other flakes with different injected laser powers are also tested, the final powers are: $1.3 ~\mu W$ (left), $6.3 ~\mu W$ (main text) and $18 ~\mu W$(right). The final 2D fits, Figure~\ref{fig_si_2D_laser}, are shown here as well as the residuals of the DG and double linear fits, Figure~\ref{fig_si_res_other_pow}.

\subsection{Dose fit}

\begin{figure}
    \centering
    \includegraphics[width=0.8\linewidth]{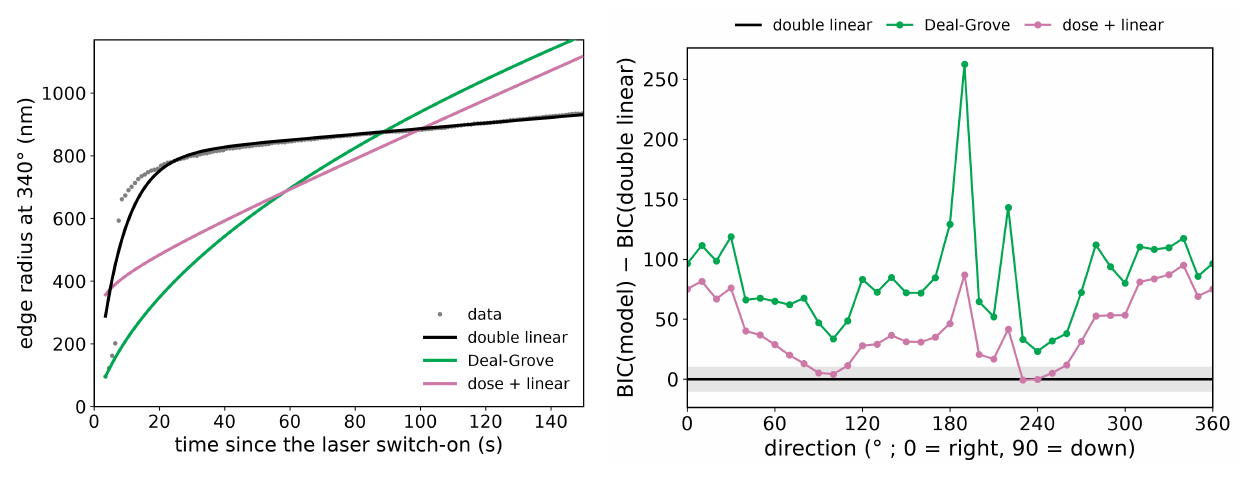}
    \caption{Exemplary dose fit for one direction (left) and the BIC for the models relative to the double linear (right). }
    \label{fig_si_dose}
\end{figure}

A logarithmic dose is also tested for the fast component of the degradation expansion, but it never beats the double linear fit. This fit does perform better than DG, another indication that DG is not the right model to use for this situation. Figure~\ref{fig_si_dose}

\begin{figure}
    \centering
    \includegraphics[width=0.8\linewidth]{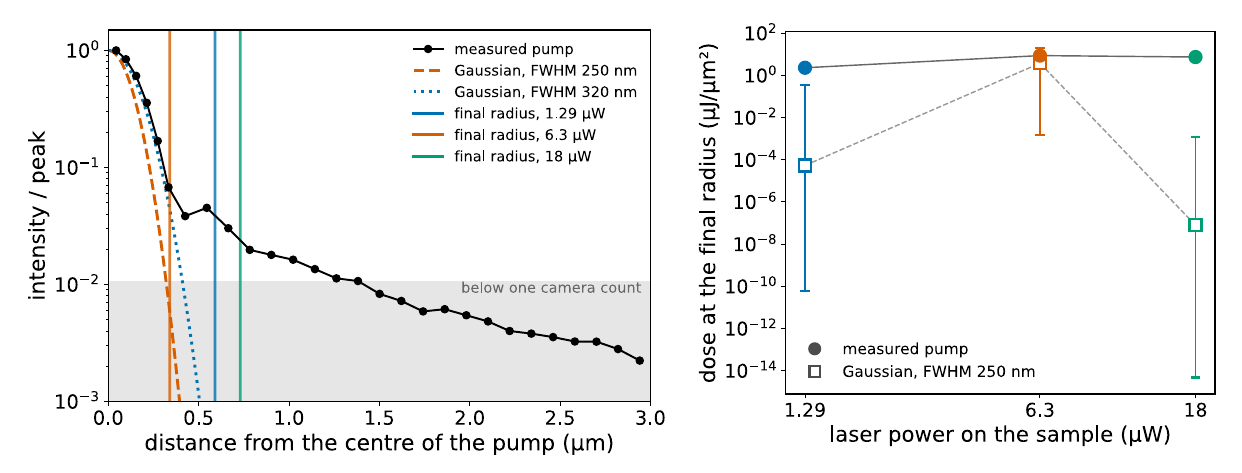}
    \caption{Crossover radius for each power and power at the crossover location, using the real measured pump.}
    \label{fig:placeholder}
\end{figure}

Furthermore, we find the crossover radius and find the dose at the location for the measured pump. As a first approximation, the Gaussian profile does a good job at estimating the crossover (final) radius for the two lower powers, but fails at the highest power. It is necessary to take into account the shape of the pump, with slightly larger tails than a pure gaussian profile, to find the crossover radius for that power. We find that the actual power at the final radius (measured) is constant once this is taken into consideration, which further solidifies the first component being directly related to the laser. Figure~\ref{fig:placeholder}

\end{document}